\documentclass[letterpaper]{article}
\usepackage{aaai2027}
\nocopyright
\usepackage[hyphens]{url}
\usepackage{graphicx}
\usepackage{natbib}
\usepackage{caption}
\usepackage{algorithm}

\usepackage{newfloat}
\usepackage{listings}
\DeclareCaptionStyle{ruled}{labelfont=normalfont,labelsep=colon,strut=off}
\floatstyle{ruled}
\newfloat{listing}{tb}{lst}{}
\floatname{listing}{Listing}

\usepackage{booktabs}

\title{To Schedule or Not to Schedule: A Simple Learning-Augmented Algorithm\\for Online Scheduling with Rejections}
\author{
    Kaito Baba\textsuperscript{\rm 1},
    Evripidis Bampis\textsuperscript{\rm 2},
    Giorgos Mitropoulos\textsuperscript{\rm 2},
    Aris Pagourtzis\textsuperscript{\rm 3,\rm 4}
}
\affiliations{
    \textsuperscript{\rm 1}The University of Tokyo, Tokyo, Japan\\
    \textsuperscript{\rm 2}Sorbonne Universit\'e, CNRS, LIP6, F-75005 Paris, France\\
    \textsuperscript{\rm 3}National Technical University of Athens, 15780 Athens, Greece\\
    \textsuperscript{\rm 4}Archimedes, Athena RC, 15125 Marousi, Greece\\
    baba-kaito662@g.ecc.u-tokyo.ac.jp,
    evripidis.bampis@lip6.fr,
    georgios.mitropoulos@lip6.fr,
    pagour@cs.ntua.gr
}

\usepackage[noend]{algpseudocode}
\usepackage{dsfont}
\usepackage{amsmath}
\usepackage{amssymb}
\usepackage[capitalise]{cleveref}

\usepackage{amsthm}
\usepackage{thmtools}
\usepackage{thm-restate}
\theoremstyle{plain}
\newtheorem{theorem}{Theorem}[section]

\newtheorem{lemma}[theorem]{Lemma}
\newtheorem{corollary}[theorem]{Corollary}
\theoremstyle{definition}

\theoremstyle{remark}

\usepackage{xspace}
\makeatletter
  \DeclareRobustCommand\onedot{\futurelet\@let@token\@onedot}
  \def\@onedot{\ifx\@let@token.\else.\null\fi\xspace}
\makeatother

\newcommand\ie{i.e\onedot}

\renewcommand{\paragraph}[1]{\vspace{0.22em}\noindent\textbf{#1}}

\begin{document}

\maketitle

\begin{abstract}
We consider the classical online scheduling problem with rejections on identical parallel machines to minimize the sum of makespan and total rejection penalty. Adopting a learning-augmented framework, we investigate how predictions of unknown quality can improve performance. We introduce a novel prediction model where each job arrives with an unreliable binary suggestion to either accept or reject it. Based on this model, we propose an algorithm that uses a continuous trust parameter to adjust the rejection threshold according to the provided prediction. We show that these predictions admit natural error measures that yield strong performance guarantees. Specifically, our analysis proves that when predictions are perfectly accurate and fully trusted, the competitive ratio of the algorithm approaches $2 - 1/m$, which is optimal among algorithms that list-schedule the accepted jobs, improving upon the classical $1+\phi$ barrier that is the best possible asymptotic ratio without predictions.
Furthermore, the performance degrades smoothly as the prediction error increases. Finally, the algorithm provides a robustness guarantee that asymptotically matches the best-known classical bounds when predictions are completely distrusted. Numerical experiments confirm our theoretical findings.
\end{abstract}

\section{Introduction}

We study online scheduling with rejections on $m$ identical parallel machines.
Jobs arrive one by one, and each job must be either accepted and irrevocably assigned to a machine or rejected at the cost of its penalty.
The objective is to minimize the makespan of the accepted jobs plus the total penalty of the rejected jobs.
Such a tradeoff arises naturally in real-world computing, manufacturing, and service systems, where processing every request may cause excessive congestion, while discarding work may incur lost value~\citep{Engels,SHABTAY20121087}.
Scheduling with rejections provides a simple abstraction of this tension between resource utilization and selective admission.

The problem was introduced in the seminal paper of \citet{original}, where both the online and the offline variants were studied.
For the online problem on any number of identical machines, they gave a $(1+\phi)$-competitive algorithm, where $\phi$ is the golden ratio, as well as an improved $\phi$-competitive algorithm for two machines.
More recently, \citet{yang} obtained improved guarantees for small numbers of machines.
However, the asymptotic competitive ratio with respect to the number of machines has remained unchanged for three decades.
These classical algorithms provide worst-case guarantees without auxiliary information and cannot exploit patterns learned from related instances.

In recent years, algorithms with predictions, also known as \textit{learning-augmented algorithms}, have attracted growing attention~\citep{NEURIPS2018_73a427ba,pmlr-v80-lykouris18a}. These algorithms seek to exploit the high-quality predictions made increasingly available by recent advances in machine learning, without assuming that the predictions are always accurate.
Their performance is commonly evaluated along three dimensions: \emph{consistency} asks for an improved
guarantee when the predictions are accurate; \emph{robustness} requires a worst-case guarantee under arbitrary predictions; and
\emph{smoothness} asks that the guarantee deteriorate gradually as the prediction error increases.

Existing learning-augmented scheduling models commonly provide predictions of numerical input parameters, such as processing times, predictions of scheduling actions, and an ordering of the jobs~\citep{ImKQP21/spaa,LinderM22,BampisKLP23}.
In scheduling with rejections, however, the central uncertainty is not only how to schedule a job, but whether the job should be processed at all.
Moreover, the two types of decision errors affect the objective differently.
Rejecting a job that should have been accepted incurs its rejection penalty but saves its load, whereas accepting a job that should have been rejected adds load but may create a new makespan bottleneck.
This asymmetry calls for a prediction model and error measures tailored to the combined makespan-and-penalty objective.

We therefore consider a minimal job-level prediction model in which each job arrives with one bit of advice: label \texttt{A} suggests accepting the job, whereas label \texttt{R} suggests rejecting it.
Equivalently, the predictions specify a predicted accepted set.
This viewpoint is related to the predicted solution-set framework for offline combinatorial optimization introduced by \citet{antoniadis2025approximation}; however, our online setting adds two difficulties.
Decisions must be made irrevocably as jobs arrive, and accepting a job also creates an online machine-assignment problem whose cost depends on the interaction among all accepted jobs.

Our algorithm builds on the cumulative-penalty threshold scheme of \citet{original}. Upon the arrival of a job, the algorithm first determines if it qualifies for \emph{desk-rejection} (if its rejection weight is at most equal to its load). For jobs outside this set, it maintains a counter of previously rejected penalties and compares it against a prediction-dependent threshold. As in prior learning-augmented algorithms~\citep{NEURIPS2018_73a427ba,NEURIPS2020_e834cb11,angelopoulos_et_al:LIPIcs.ITCS.2020.52}, we introduce a trust parameter $\lambda\in(0,1]$: an \texttt{A} prediction lowers the rejection threshold (making it harder to reject), while an \texttt{R} prediction raises it. Accepted jobs are assigned via list scheduling~\citep{Graham}. When $\lambda=1$, the two thresholds coincide and the predictions are actually ignored.
As $\lambda$ decreases, the algorithm places greater weight on the predictions, while retaining the ability to override them through its cumulative-penalty counter.

Our main contributions are as follows.
\begin{itemize}
  \item
  \textbf{Prediction model and error measures.}
  We introduce a binary prediction model in which each arriving job is
  predicted to be either accepted or rejected. We define objective-aware
  false-negative and false-positive errors that capture
  the excess rejection cost and the makespan overflow caused by incorrect
  predictions, respectively.

  \item
  \textbf{A trust-parameterized online algorithm.}
  We design a simple threshold-based algorithm that incorporates the
  predictions through a continuous trust parameter
  $\lambda\in(0,1]$~\citep{NEURIPS2018_73a427ba,NEURIPS2020_e834cb11,angelopoulos_et_al:LIPIcs.ITCS.2020.52}. The algorithm can override incorrect predictions,
  and reduces to the classical prediction-free algorithm of
  \citet{original} when $\lambda=1$.

  \item
  \textbf{Consistency, optimal within list scheduling.}
  We show that binary accept--reject predictions do not eliminate the online machine-assignment difficulty: any learning-augmented algorithm using list scheduling for the accepted jobs has consistency at least $2-1/m$.
  Our algorithm approaches this lower bound arbitrarily closely when the predictions are perfectly accurate and fully trusted.
  For an arbitrary number of machines, this ratio asymptotically tends to $2$, breaking the classical $1+\phi$ barrier that is the best possible asymptotic ratio without predictions.

  \item
  \textbf{Smoothness and robustness.}
  We prove an error-dependent guarantee in which the performance degrades additively with the false-positive and false-negative errors.
We also optimize the algorithm's threshold and establish a worst-case robustness guarantee under arbitrary predictions, recovering the classical bound when $\lambda=1$.
\end{itemize}

Our contribution thus lies in guaranteeing consistency, robustness, and smoothness simultaneously, with a single simple algorithm that uses one bit of advice per job.

\section{Related Work}

\paragraph{Scheduling with rejections.}
Scheduling with rejections was introduced by \citet{original}, who studied both the offline and online variants on identical parallel machines.
Their work established approximation results for the offline problem and competitive upper and lower bounds for the online problem, including a matching asymptotic lower bound of $1+\phi$.
\citet{Seiden} extended the online model to preemptive scheduling, where an accepted job may be interrupted and resumed, and derived both upper and lower bounds for the makespan-plus-penalty objective.
For unit-time jobs on three machines, \citet{Epstein} obtained a tight competitive ratio in both the preemptive and non-preemptive settings.
More recently, \citet{yang} gave optimal competitive ratios for three machines and general processing times in both settings, while improving the known guarantees for several small values of $m$.
Related work has considered other machine environments, restricted job classes, and variants of the rejection model or objective~\citep{Dosa,He,Engels,Epstein2,Epstein3}.

\paragraph{Learning-augmented algorithms and scheduling.}
The modern learning-augmented framework emerged from early work on caching and online optimization~\citep{pmlr-v80-lykouris18a,NEURIPS2018_73a427ba}.
Broader perspectives and general robustness--consistency tradeoffs are discussed in~\citep{MV21,MV-opinion22,WeiZ20/nips}.
The framework has since been applied to caching and other online metric problems~\citep{pmlr-v80-lykouris18a,AntoniadisCE0S20,rohatgi2020near,Wei20},
ski rental~\citep{angelopoulos_et_al:LIPIcs.ITCS.2020.52,pmlr-v97-gollapudi19a,WangL20},
and online routing~\citep{DBLP:conf/esa/BampisEGHLSX23,evripidis2,megow2,lak2},
among many other problems.
Within scheduling, learning-augmented algorithms have been developed for average completion time~\citep{BDKLP22,ImKQP21/spaa,NEURIPS2018_73a427ba,LinderM22},
makespan and load balancing~\citep{BampisKLP23,LX21,LMRX21,ZLZ22},
total flow time~\citep{AzarLT21,AzarLT22}, and energy minimization in speed-scaling models~\citep{Antoniadis,BamasMRS20/nips}.
These works use several forms of advice, most notably predictions of numerical input parameters, such as processing times, and action predictions, such as permutations of the jobs.

\paragraph{Predicted solution sets.}
Our prediction model is conceptually closest to the predicted solution-set framework of \citet{antoniadis2025approximation} for offline combinatorial optimization.
In that framework, each input element is accompanied by a prediction of whether it belongs to an optimal solution.
Binary predictions of membership in an optimal solution that arrive online have also been studied for online interval selection~\citep{karavasilis2025interval,antoniadis2026switching}, which involves no machine assignment.
Our accept--reject labels have the same semantic interpretation for the set of accepted jobs, but the online scheduling setting introduces two coupled sources of difficulty: admission decisions must be made irrevocably before future jobs are known, and every accepted job must be assigned online to a machine.
Consequently, prediction errors interact not only with the selected set but also with the makespan produced by the online assignment.
To the best of our knowledge, learning-augmented scheduling with rejections under the makespan-plus-penalty objective has not been studied.

\section{Problem Setup}
\label{sec:problem-setup}

In this section, we introduce the problem formulation, prediction model, and error measures used throughout the paper.

\subsection{Problem Definition and Notation}

We consider $n$ jobs indexed by $[n]\triangleq\{1,\ldots,n\}$, to be scheduled on $m\geq2$ identical parallel machines. Each job $j\in[n]$ has a processing time $p_j>0$ and a nonnegative rejection penalty $w_j$. For any set $X\subseteq[n]$, we write

\vspace{-2mm}
\begin{equation}
  W(X)\triangleq\sum_{j\in X}w_j,
  \qquad
  L(X)\triangleq\frac{1}{m}\sum_{j\in X}p_j.
  \label{eq:set-functions}
\end{equation}
Thus, $W(X)$ is the total rejection penalty of $X$, whereas $L(X)$ is its average load over the $m$ machines. Throughout the paper, a maximum over an empty set is defined to be zero.

For a feasible solution $S$, let $A(S)$ and $R(S)$ denote the sets of jobs accepted and rejected by $S$, respectively. We write $C_{\max}(A(S))$ for the makespan of the jobs in $A(S)$ under the machine assignment specified by $S$. The objective value of $S$ is

\vspace{-3mm}
\begin{equation}
  \smash{\operatorname{cost}(S)
  \triangleq C_{\max}(A(S))+W(R(S)).}
  \label{eq:solution-cost}
\end{equation}
For a fixed optimal offline solution $S^\star$, we write
\begin{equation}
  \begin{aligned}
    A^\star&\triangleq A(S^\star),
    &\qquad
    R^\star&\triangleq R(S^\star),\\[-3pt]
    C^\star&\triangleq C_{\max}(A^\star),
    &
    \mathrm{OPT}&\triangleq C^\star+W(R^\star).
  \end{aligned}
  \label{eq:reference-optimum}
\end{equation}
For the solution $S_{\mathrm{ALG}}$ produced by our algorithm, we write
\begin{equation}
  \begin{aligned}
    A&\triangleq A(S_{\mathrm{ALG}}),
    &\qquad
    R&\triangleq R(S_{\mathrm{ALG}}),\\[-3pt]
    C_{\mathrm{ALG}}&\triangleq C_{\max}(A),
    &
    \mathrm{ALG}&\triangleq C_{\mathrm{ALG}}+W(R).
  \end{aligned}
  \label{eq:algorithm-cost}
\end{equation}

\subsection{Binary Prediction Model}

The defining feature of scheduling with rejections is the decision to accept or reject each job. Thus, we use a binary~prediction that directly targets this decision.
The resulting model requires only one bit of predictive information per job.

Formally, each job $j$ arrives with a prediction
$\widehat y_j\in\{\texttt A,\texttt R\}$ suggesting whether to accept or reject it. The predictions are arbitrary; only the error measures below are defined with respect to an optimal solution, and since the analysis uses only the optimality of $S^\star$, all guarantees hold for every optimal solution. We define
\begin{equation}
  \smash{\widehat A
  \triangleq
  \{j\in[n]\mid\widehat y_j=\texttt A\},
  \quad
  \widehat R
  \triangleq
  \{j\in[n]\mid\widehat y_j=\texttt R\}.}
  \label{eq:prediction-sets}
\end{equation}
Thus, $\smash{\widehat A}$ and $\smash{\widehat R}$ denote the sets of jobs predicted to be accepted and rejected, respectively.
The predictions are \emph{perfect} when $\smash{\widehat A=A^\star}$ and $\smash{\widehat R=R^\star}$.
Note that the prediction reveals only an accept-or-reject label; it provides no information about future processing times or about machine assignments.

\subsection{Prediction Error Measures}

Merely counting errors would treat jobs with different costs equally.
Moreover, predicting rejection for a job accepted by the reference optimum and predicting acceptance for a job rejected by it affect the objective in different ways.
We therefore measure these two types of prediction error separately.

To formalize this distinction, we adopt the false-positive\allowbreak/\allowbreak false-negative
decomposition for predicted solution sets used in learning-augmented
combinatorial optimization~\citep{antoniadis2025approximation}, and define the false-negative and false-positive sets as
\begin{equation}
  \smash{F^-\triangleq A^\star\cap\widehat R,
  \qquad
  F^+\triangleq R^\star\cap\widehat A.}
  \label{eq:prediction-error-sets}
\end{equation}
Equivalently, the predictions are perfect when $\smash{F^-\!\!=F^+\!\!=\varnothing}$.

We next turn these sets into cost-sensitive error measures tailored to the scheduling-with-rejections objective.
We begin by introducing the set of \emph{desk-rejected} jobs; based on the classical algorithm of \citet{original}, these are the jobs whose rejection penalty does not exceed their average load:

\vspace{-1.5mm}
\begin{equation}
  \mathcal D
  \triangleq
  \left\{
    j\in[n]\;\middle|\;
    w_j\leq\frac{p_j}{m}
  \right\}.
  \label{eq:desk-rejected-set}
\end{equation}

For a false negative $j\in F^-$\!, rejecting the job incurs $w_j$ but avoids its execution, saving $p_j/m$ in average machine load. We therefore treat the effective net cost of this error as $w_j - p_j/m$, which is positive exactly when $j \notin \mathcal{D}$.
Nonpositive net costs from desk-rejected jobs do not represent additional loss and should not offset positive net cost from other jobs.
We therefore define the false-negative error as

\vspace{-2mm}
\begin{equation}
  \begin{aligned}
    \eta^-
    &\triangleq
    W(F^-\setminus\mathcal D)-L(F^-\setminus\mathcal D)\\
    &=\sum_{j\in F^-}
    \left(w_j-\frac{p_j}{m}\right)_+,
  \end{aligned}
  \label{eq:false-negative-error}
\end{equation}
where $\smash{(x)_+\triangleq\max\{x,0\}}$.

Since every job accepted by the algorithm lies outside $\mathcal D$, i.e., satisfies $p_j/m<w_j$, the accepted false positives satisfy $L(A\cap F^+)\leq W(A\cap F^+)\leq W(R^\star)$, regardless of their number. Their total average load is thus paid for by the penalties of the optimum.
For false positives, a single large job incorrectly predicted as acceptable can create a makespan bottleneck, but only its excess beyond the reference optimal makespan $C^\star$ contributes additional error. We therefore define the false-positive error as

\vspace{-2.5mm}
\begin{equation}
\smash{\eta^+
\triangleq
\max_{j\in F^+}
\left(p_j-C^\star\right)_+.}
\label{eq:false-positive-error}
\end{equation}
Both $\eta^-$ and $\eta^+$ are nonnegative, and perfect predictions imply $\eta^-=\eta^+=0$.

\section{A Simple Learning-Augmented Algorithm}

In this section, we present a learning-augmented algorithm for minimizing the sum of the makespan and the penalties of rejected jobs. Its pseudocode is given in \cref{algo}. As outlined earlier, the algorithm maintains a cumulative sum of rejected penalties to establish a rejection threshold, as in~\citet{original}. This threshold is dynamically scaled by a trust parameter $\lambda \in (0,1]$ based on the provided prediction, and any accepted jobs are assigned using list scheduling.

Besides the trust parameter $\lambda$, the algorithm uses a base threshold parameter $a>0$, which will be chosen as a function of $\lambda$ in \cref{sec:analysis}. For a job $j$, let $R_{<j}$ denote the set of jobs rejected before the arrival of $j$. The counter $B$ stores the total rejection penalty of the jobs in $R_{<j}\setminus\mathcal{D}$. Upon the arrival of $j$, the algorithm first rejects it immediately if $j\in\mathcal{D}$. Otherwise, it compares $B+w_j$ with $\lambda a p_j$ under an \texttt{A} prediction and with $\frac{a}{\lambda}p_j$ under an \texttt{R} prediction. If the corresponding threshold is not exceeded, the algorithm rejects $j$ and adds $w_j$ to $B$; otherwise, it accepts $j$ and assigns it to a least-loaded machine.
\begin{algorithm}[t]
  \caption{Simple Learning-Augmented Algorithm for Scheduling with Rejections}
  \label{algo}
  \begin{algorithmic}[1]
    \State \textbf{Initialize:} $B \gets 0$ \Comment{Running penalty sum of jobs $\notin \mathcal{D}$}
    \State \textbf{On arrival of job} $j$:
    \If{$w_j \le p_j/m$} \Comment{The job belongs in $\mathcal{D}$}
        \State Reject job $j$
    \Else
        \If{prediction said \texttt{A}}
            \If{$B + w_j \le \lambda a \cdot p_j$}
\State Reject job $j$ and update $B \gets B + w_j$
            \Else
                \State Accept job $j$ and schedule via list scheduling
            \EndIf
        \EndIf
        \If{prediction said \texttt{R}}
            \If{$B + w_j \le \frac{a}{\lambda} \cdot p_j$}
\State Reject job $j$ and update $B \gets B + w_j$
            \Else
                \State Accept job $j$ and schedule via list scheduling
            \EndIf
        \EndIf
    \EndIf
  \end{algorithmic}
\end{algorithm}

By induction on the arrival sequence, immediately before processing each job $j$, the counter satisfies
\begin{equation}
    B = W(R_{<j}\setminus\mathcal{D}).
\label{eq:counter-invariant}
\end{equation}
Indeed, rejecting a job outside $\mathcal{D}$ increases both sides by its penalty, whereas accepting a job or rejecting a job in $\mathcal{D}$ leaves both sides unchanged.

\section{Competitive Analysis}\label{sec:analysis}

In this section, we establish performance guarantees for our learning-augmented algorithm. The analysis separates the difficulty of deciding which jobs to reject from that of scheduling the accepted jobs online. We first derive bounds for arbitrary values of the trust parameter $\lambda\in(0,1]$ and base threshold multiplier $a>0$, and then choose $a$ as a function of $\lambda$ to obtain the desired consistency-robustness~tradeoff.

Our analysis unfolds in four steps. We first establish a lower bound, applicable even under perfect binary predictions. We then derive a structural bound on the algorithm's cost, isolating the contribution of its rejection decisions from the list-scheduling guarantee for accepted jobs. Using that, we establish a worst-case robustness guarantee under arbitrary predictions. Finally, we refine the analysis using decision-dependent error quantities and derive the consistency and smoothness guarantees as functions of the prediction error.

\subsection{Hardness Result for the Prediction Model}

In this subsection, we establish a baseline hardness result for our binary prediction model. Recall that the prediction accompanying a job indicates only whether it should be accepted or rejected. Even when every prediction is correct, the algorithm receives no information about future processing times or suitable machine assignments. Thus, the accepted jobs must still be scheduled under the online uncertainty. 

We formalize this limitation in \cref{thm:hardness}, which shows that a learning-augmented algorithm cannot achieve a consistency better than the tight competitive ratio of its underlying scheduling subroutine.

\begin{restatable}{theorem}{thmHardness}\label{thm:hardness}
  Let $\mathcal{S}$ be an online algorithm for makespan minimization on $m$ identical machines whose tight competitive ratio is $c\geq 1$. Any learning-augmented algorithm for online scheduling with rejections that utilizes $\mathcal{S}$ to schedule the accepted jobs and relies solely on binary predictions (either \textup{\texttt{A}} or \textup{\texttt{R}}) cannot achieve a competitive ratio strictly smaller than $c$. This holds even if the predictions are perfectly accurate, and hence $\eta^+=\eta^-=0$.
\end{restatable}

The formal proof is deferred to \cref{appendix:hardness}. Intuitively, by setting all rejection penalties to a sufficiently large finite value, any competitive algorithm is forced to accept all jobs, thereby facing the exact worst-case online arrivals of the standard problem without any predictive advantage regarding machine assignment.

Consequently, using list scheduling~\citep{Graham} for accepted jobs implies the following lower bound.

\begin{corollary}\label[corollary]{cor:list-scheduling-consistency-lower-bound}
  Any learning-augmented algorithm in the above framework that uses list scheduling for the accepted jobs has consistency at least $\smash{2-\frac{1}{m}}$.
\end{corollary}

This lower bound is specific to the list-scheduling framework; it does not exclude a better consistency for algorithms that schedule the accepted jobs with a stronger online makespan algorithm, or that receive richer predictions.

\subsection{A Structural Bound on the Algorithm's Cost}

We first establish a structural inequality underpinning all subsequent guarantees. The argument follows the standard load bound for list scheduling~\citep{Graham,original} and is independent of the predictions and of the choice of $a$ and $\lambda$. It assumes only that accepted jobs are assigned by list scheduling and that every job in $\mathcal{D}$ is rejected.

\begin{restatable}[Structural bound]{lemma}{lemStructuralBound}\label[lemma]{lem:structural-bound}
  Let $A$ and $R$ be the sets of jobs accepted and rejected by the algorithm, respectively, and define

  \vspace{-2mm}
  \begin{equation}
    \smash{P \triangleq \max_{j\in A} p_j
    \quad\text{and}\quad
    E \triangleq (R\setminus\mathcal{D})\cap A^\star.}
    \label{eq:structural-definitions}
  \end{equation}

  \vspace{-1mm}
  \noindent Then

  \vspace{-6mm}
  \begin{equation}
    \mathrm{ALG}
    \leq
    \mathrm{OPT}
    +\left(1-\frac{1}{m}\right)P
    +W(E)-L(E).
    \label{eq:structural-bound}
  \end{equation}
\end{restatable}

\begin{proof}[Proof Sketch] The proof relies on a standard load-bounding argument combined with a decomposition of the rejected sets. Because this analysis is taken directly from \citet{original}, we omit it here and provide the full proof in \cref{appendix:structural_bound} for completeness.
\end{proof}

\vspace{-1mm}

The lemma absorbs the total load of jobs accepted by the algorithm but rejected by the optimum into the baseline $\mathrm{OPT}$ term; their only remaining contribution is through the largest accepted job $P$. It therefore remains to bound the nonnegative discrepancy $W(E)-L(E)$, corresponding to jobs rejected by the algorithm but accepted by the optimum.

\vspace{-1mm}
\subsection{The Robustness Guarantee}
\label{sec:robustness}
\vspace{-0.5mm}

We now derive a worst-case guarantee that holds for arbitrary predictions.
The overall proof builds on the classical competitive analysis of~\citet{original}, with new bounds needed to handle our two prediction-dependent thresholds. The resulting robustness guarantee is stated below.

\vspace{-0.5mm}
\begin{restatable}[Robustness]{theorem}{thmRobustness}\label{thm:robustness}
  Assume $m\geq2$ and let $\lambda\in(0,1]$. Define
  $
    \Delta_\lambda
    \triangleq
    \sqrt{
      (m-1-\lambda^2)^2
      +4\lambda^2m(m-1)
    }
  $.
  Set

  \vspace{-2mm}
  \begin{equation}
    a(\lambda)
    \triangleq
    \frac{
      \Delta_\lambda-(m-1-\lambda^2)
    }{2\lambda m}.
    \label{eq:a(lambda)}
  \end{equation}
  
  \vspace{-1mm}
  \noindent
  Then, under arbitrary predictions, the algorithm satisfies

  \vspace{-2.5mm}
  \begin{equation}
    \mathrm{ALG}
    \leq
    c(\lambda)\,\mathrm{OPT},
    \label{eq:robustness-guarantee}
  \end{equation}
  \vspace{-4mm}
  
  \noindent where

  \vspace{-6mm}
  \begin{equation}
    c(\lambda)
    \triangleq
    1+
    \frac{
      m-1-\lambda^2+\Delta_\lambda
    }{2\lambda^2m}.
    \label{eq:robust_competitive_ratio}
  \end{equation}
  Moreover, $a(\lambda)$ minimizes the worst-case upper bound established in the proof over all $a>0$.
\end{restatable}

\begin{proof}[Proof sketch]

The proof bounds the worst-case competitive ratio by first controlling the residual term $W(E)\!-\!L(E)$ in~\eqref{eq:structural-bound}, and then splitting the analysis based on how the largest accepted job size, $P$, compares to the optimal makespan~$C^\star$.

To bound $W(E)-L(E)$, we use the larger of the two prediction-dependent rejection threshold factors, $a/\lambda$,
regardless of the prediction attached to each job in $E$. Examining the last job to arrive in $E$, we leverage the counter invariant~\eqref{eq:counter-invariant} and the rejection condition to
upper-bound the total weight $W(E)$ by a multiple of $C^\star$.
Applying the rejection condition across all jobs in $E$ then yields a worst-case bound on the residual discrepancy in terms of~$a$.

We next analyze two cases.
In Case 1 ($P\!\leq\! C^\star$), substituting the residual bound into~\eqref{eq:structural-bound} gives a bound dominated by $F_\lambda(a)$ when $a\!>\!\lambda/m$.
In Case 2 ($P\!>\!C^\star$), a largest accepted job must belong to $R^\star$.
Bounding its size in terms of $W(E)+W(R^\star)$ yields a bound dominated by $\max\{F_\lambda(a),G_\lambda(a)\}$.
Here, $F_\lambda$ and $G_\lambda$, defined in \cref{appendix:robustness}, are increasing and decreasing, respectively.

For $0<a\leq\lambda/m$, the competitive ratio is bounded by $G_\lambda(a)$; for $a>\lambda/m$, it is bounded by $\max\{F_\lambda(a),G_\lambda(a)\}$. Since $F_\lambda$ is increasing, $G_\lambda$ is decreasing, and their intersection lies above $\lambda/m$, this worst-case bound is minimized by setting $F_\lambda(a)=G_\lambda(a)$.
The unique positive root of the resulting quadratic equation is exactly the tuned threshold $a(\lambda)$, which yields the competitive ratio $c(\lambda)$ of Equation~\eqref{eq:robust_competitive_ratio}. The full proof is deferred to \cref{appendix:robustness}.
\end{proof}

\Cref{thm:robustness} provides a worst-case safety guarantee independent of prediction accuracy. 
For a fixed $\lambda$, the base threshold $a(\lambda)$ balances two opposing risks. Increasing $a$ makes the algorithm more willing to reject jobs, raising the bound $F_\lambda(a)$, whereas decreasing $a$ makes it more willing to accept jobs, raising $G_\lambda(a)$. The chosen value $a(\lambda)$ equalizes these bounds, yielding the worst-case competitive ratio $c(\lambda)$.
When $\lambda=1$, both prediction-dependent thresholds equal to $a(1)p_j$, so the algorithm makes the same decision regardless of whether the prediction is \texttt{A} or \texttt{R}. The predictions are therefore ignored, and the algorithm reduces to the prediction-free algorithm of~\citet{original}. Accordingly, \cref{thm:robustness} recovers its parameter choice and competitive ratio.

\subsection{Consistency and Smoothness}
\label{sec:consistency}

We now refine the structural analysis by charging only the prediction mistakes that remain uncorrected by the algorithm. We partition the residual set $E=(R\setminus\mathcal D)\cap A^\star$ according to the prediction:
\begin{equation}
  E_A\triangleq E\cap\widehat A,
  \qquad
  E_R\triangleq E\cap\widehat R.
  \label{eq:residual-prediction-partition}
\end{equation}

Using this partition, we introduce the following algorithm-dependent quantities used only in the analysis to isolate the parts of the prediction errors relevant to the actual
execution:
\begin{equation}
  \!\!\eta^-_{\mathrm{ALG}}\!
  \triangleq
  W(E_R)\!-\!L(E_R),
  \;\;
  \eta^+_{\mathrm{ALG}}\!
  \triangleq
  \!\!\!\!\max_{j\in A\cap F^+}\!\!
    (p_j-C^\star)_+.\!\!
  \label{eq:algorithmicerror}
\end{equation}
The false-negative quantity $\eta^-_{\mathrm{ALG}}$ charges only false negatives that the algorithm ultimately rejects outside $\mathcal D$.
The false-positive quantity $\eta^+_{\mathrm{ALG}}$ records the largest processing-time excess
over $C^\star$ among false positives that the algorithm ultimately
accepts.
The predictor-level quantities $\eta^-$ and $\eta^+$ remain our primary measures of prediction quality because they are independent of how the algorithm responds.
By definition, the two levels satisfy
\begin{equation}
  0\leq\eta^-_{\mathrm{ALG}}\leq\eta^-,
  \qquad
  0\leq\eta^+_{\mathrm{ALG}}\leq\eta^+.
  \label{eq:algorithmic-error-dominance}
\end{equation}

We first control the contribution of $E_A$, whose jobs are rejected despite receiving an \texttt{A} prediction. The following argument is the prediction-sensitive counterpart of \cref{lem:residual-rejection-bound}.

\begin{restatable}[Prediction-sensitive residual bound]{lemma}{lemPredictionSensitiveResidualBound}
  \label[lemma]{lem:prediction-sensitive-residual-bound}
  For every $a>0$ and $\lambda\in(0,1]$,
  \begin{equation}
    W(E_A)\leq\lambda a C^\star
    \label{eq:predicted-accepted-residual-penalty}
  \end{equation}

  \vspace{-2mm}
  \noindent and

  \vspace{-4mm}
  \begin{equation}
    W(E_A)-L(E_A)
    \leq
    \left(\lambda a-\frac{1}{m}\right)_{\!\!+}C^\star.
    \label{eq:predicted-accepted-residual-discrepancy}
  \end{equation}
\end{restatable}

The proof is deferred to \cref{appendix:prediction-sensitive-residual-bound}.
Since $E=E_A\mathbin{\dot\cup}E_R$, \cref{lem:structural-bound,lem:prediction-sensitive-residual-bound} and the definition of $\eta^-_{\mathrm{ALG}}$ yield the following error-sensitive inequality:
\begin{equation}
  \!\!\mathrm{ALG}
  \!\leq\!
  \mathrm{OPT} +
  \left(1-\frac{1}{m}\right)\!P +
  \left(\lambda a-\frac{1}{m}\right)_{\!\!+}\!\!\!C^\star +
  \eta^-_{\mathrm{ALG}}.\!\!
  \label{eq:error-sensitive-structural-bound}
\end{equation}

We next specialize to the choice $a=a(\lambda)$ from \cref{thm:robustness} and collect the resulting bounds into a smoothness guarantee.

\begin{theorem}[Smoothness]\label{thm:smoothness}
  Assume $m\geq2$ and $\lambda\in(0,1]$, and set $a=a(\lambda)$ as in~\eqref{eq:a(lambda)}. Define
  \begin{equation}
    \!\!\rho(\lambda)
    \hspace{-0.05em}
    \triangleq
    \hspace{-0.05em}
    1
    \hspace{-0.05em}+\hspace{-0.05em}
    \left(1-\frac{1}{m}\right)\!\!
    \left(
      \lambda^2
      \hspace{-0.02em}+\hspace{-0.02em}
      \frac{\lambda}{a(\lambda)}
    \right)
    \hspace{-0.05em}+\hspace{-0.05em}
    \left(\lambda a(\lambda)-\frac{1}{m}\right)_{\!\!+}\!\!\!.\!\!
    \label{eq:smoothness-coefficient}
  \end{equation}

  \vspace{-2mm}
  \noindent Then
  
  \vspace{-5mm}
  \begin{equation}
    \begin{aligned}
      \mathrm{ALG}
      &\leq
      \rho(\lambda)\,\mathrm{OPT}
      +\left(1-\frac{1}{m}\right)\eta^+_{\mathrm{ALG}}\\[-1pt]
      &\qquad\qquad+
      \left(
        1+
        \left(1-\frac{1}{m}\right)
        \frac{\lambda}{a(\lambda)}
      \right)\eta^-_{\mathrm{ALG}}\\
      &\leq
      \rho(\lambda)\,\mathrm{OPT}
      +\left(1-\frac{1}{m}\right)\eta^+\\[-1pt]
      &\qquad\qquad+
      \left(
        1+
        \left(1-\frac{1}{m}\right)
        \frac{\lambda}{a(\lambda)}
      \right)\eta^-.
    \end{aligned}
    \label{eq:prediction-smoothness-bound}
  \end{equation}
\end{theorem}

\begin{proof}
  For brevity, write $r\triangleq1-1/m$ and
  $\alpha_\lambda\triangleq(\lambda a-1/m)_+$ throughout the proof.
  We distinguish which type of prediction is attached to a largest job accepted by the algorithm. To make the cases exhaustive even when both prediction classes contain a largest job, define
  \begin{equation}
    \begin{aligned}
      P_A
      \triangleq
      \max_{j\in A\cap\widehat A} p_j,
      \quad
      P_R
      \triangleq
      \max_{j\in A\cap\widehat R} p_j.
    \end{aligned}
    \label{eq:largest-accepted-prediction-types}
  \end{equation}
  By definition, $P=\max\{P_A,P_R\}$.

  \paragraph{Case 1: $P\leq C^\star$.}
  Applying~\eqref{eq:error-sensitive-structural-bound} with $a=a(\lambda)$ and using $C^\star\leq\mathrm{OPT}$ gives
  \begin{equation}
    \mathrm{ALG}
    \leq
    (1+r+\alpha_\lambda)\,\mathrm{OPT}
    +\eta^-_{\mathrm{ALG}}.
    \label{eq:smoothness-case-small-P}
  \end{equation}

  \paragraph{Case 2: $P\!>\!C^\star$ and $P_A\!=\!P$.}
  Let $j$ be a job in $A\cap\widehat A$ with $p_j=P$. Since $p_j>C^\star$, the optimal solution rejects $j$, so $j\in A\cap F^+$. Moreover, no accepted false positive is larger than $P$. Thus~\eqref{eq:algorithmicerror} gives
  $\eta^+_{\mathrm{ALG}}=P-C^\star$, implying $P=C^\star+\eta^+_{\mathrm{ALG}}$.
  Substituting this into~\eqref{eq:error-sensitive-structural-bound} yields
  \begin{equation}
    \mathrm{ALG}
    \leq
    (1+r+\alpha_\lambda)\,\mathrm{OPT}
    +r\eta^+_{\mathrm{ALG}}
    +\eta^-_{\mathrm{ALG}}.
    \label{eq:smoothness-case-predicted-A}
  \end{equation}

  \paragraph{Case 3: $P\!>\!C^\star$ and $P_A\!<\!P$.}
  In this case $P_R\!=\!P$. Let $j$ be a job in $A\cap\widehat R$ with $p_j=P$, and let $B_j$ be the counter immediately before its arrival. Since $P>C^\star$, we have $j\in R^\star$. The acceptance condition for a job predicted \texttt{R} gives
  \begin{equation}
    P<(\lambda/a)\left(B_j+w_j\right).
    \label{eq:predicted-R-large-job-threshold}
  \end{equation}
  As in the robustness analysis, the previously rejected jobs outside $\mathcal D$ that belong to $A^\star$ contribute at most $W(E)$, while those in $R^\star$, together with $j$, contribute at most $W(R^\star)$. Hence the counter invariant~\eqref{eq:counter-invariant} gives
  \begin{align}
      \!B_j\hspace{-0.03em}+\hspace{-0.03em}w_j
      \hspace{-0.08em}=&
      W\bigl((R_{<j}\hspace{-0.1em}\setminus\hspace{-0.2em}\mathcal D)\hspace{-0.03em}\cap \hspace{-0.03em}A^\star\hspace{-0.03em}\bigr)
      \hspace{-0.04em}+\hspace{-0.04em}
      W\bigl((R_{<j}\hspace{-0.1em}\setminus\hspace{-0.2em}\mathcal D)\cap \hspace{-0.03em}R^\star\hspace{-0.03em}\bigr)
      \hspace{-0.08em}+\hspace{-0.03em}w_j
      \notag\\
      \leq&
      W(E_A)+W(E_R)+W(R^\star).
    \label{eq:predicted-R-large-job-counter}
  \end{align}
  Using~\eqref{eq:predicted-accepted-residual-penalty} and
  $W(E_R)=L(E_R)+\eta^-_{\mathrm{ALG}}$ in
  \eqref{eq:predicted-R-large-job-threshold}--\eqref{eq:predicted-R-large-job-counter}~yields
  \begin{equation}
    P
    <
    \frac{\lambda}{a}
    \left(
      \lambda a C^\star +
      L(E_R)
      +W(R^\star)
      +\eta^-_{\mathrm{ALG}}
    \right).
    \label{eq:predicted-R-large-job-bound}
  \end{equation}
  Substituting~\eqref{eq:predicted-R-large-job-bound} into
  \eqref{eq:error-sensitive-structural-bound} gives
  \begin{equation}
    \begin{aligned}
      \mathrm{ALG}
      <{}&
      \mathrm{OPT}
      +(r\lambda^2+\alpha_\lambda)C^\star\\[-5pt]
      &\!\!\!+
      r\frac{\lambda}{a}
      \bigl(L(E_R)+W(R^\star)\bigr)
      +
      \left(1+r\frac{\lambda}{a}\right)
      \eta^-_{\mathrm{ALG}}.
    \end{aligned}\!\!\!\!\!\!\!\!
    \label{eq:predicted-R-substitution}
  \end{equation}
  Since $E_R\subseteq A^\star$,
  \begin{equation}
    L(E_R)+W(R^\star)
    \leq
    L(A^\star)+W(R^\star)
    \leq
    \mathrm{OPT}.
    \label{eq:predicted-R-optimum-charge}
  \end{equation}
  Together with $C^\star\leq\mathrm{OPT}$,
  \eqref{eq:predicted-R-substitution} therefore implies
  \begin{equation}
    \mathrm{ALG}
    \leq
    \rho(\lambda)\,\mathrm{OPT}
    +\left(1+r\lambda/a\right)
    \eta^-_{\mathrm{ALG}}.
    \label{eq:smoothness-case-predicted-R}
  \end{equation}

  It remains to verify that $\rho(\lambda)$ also dominates the coefficient in Cases~1 and~2. Dividing equation~\eqref{eq:robustness-balancing-equation} by $a(m-1)$ gives
  \begin{equation}
    \frac{\lambda}{a}
    =
    1-\frac{\lambda^2}{m-1}
    +\frac{\lambda ma}{m-1}.
  \end{equation}
  Thus, we have

  \vspace{-6mm}
  \begin{equation}
    \begin{aligned}
      \!\!\!\rho(\lambda)-(1+r+\alpha_\lambda)
      &=
      r\left(
        \lambda^2+\frac{\lambda}{a}-1
      \right)\\[-1pt]
      &=
      \frac{r}{m-1}
      \left((m-2)\lambda^2+\lambda ma\right)
      >0.
    \end{aligned}\!\!\!\!\!\!\!\!\!\!\!\!
    \label{eq:smoothness-case-dominance}
  \end{equation}
  Since both algorithmic errors are nonnegative and
  $1+r\lambda/a\geq1$, all three cases imply the first inequality
  in~\eqref{eq:prediction-smoothness-bound}. Applying
  \eqref{eq:algorithmic-error-dominance} gives the second.
\end{proof}

The first inequality in~\eqref{eq:prediction-smoothness-bound} is decision-dependent: it charges only prediction errors that remain uncorrected by the algorithm's overrides. The second replaces these quantities by the corresponding predictor-level errors and therefore gives a guarantee stated solely in terms of prediction quality.

The asymmetric error coefficients reflect the different ways in which the two types of errors affect the objective.
A false positive affects the error-dependent part of the guarantee only
when its processing time exceeds $C^\star$ and creates a makespan
overflow. The largest such overflow is scaled by the list-scheduling
factor $1-1/m$.
An uncorrected false negative already contributes with unit coefficient in the error-sensitive structural bound~\eqref{eq:error-sensitive-structural-bound}. Its rejection also increases the counter and may thereby trigger the acceptance of a large job predicted \texttt{R}. This indirect effect enters through the largest-job term in the list-scheduling bound, yielding the additional coefficient $(1-1/m)\lambda/a(\lambda)$. Thus, the coefficient of $\eta^-_{\mathrm{ALG}}$ consists of a direct unit charge plus the product of the list-scheduling factor $1-1/m$ and the acceptance-threshold factor $\lambda/a(\lambda)$.

The coefficient $\rho(\lambda)$ is the baseline factor in the error-dependent smoothness bound. Under perfect predictions, the case analysis can be refined because $E_R=\varnothing$, yielding the sharper consistency guarantee below.

\begin{figure*}[t]
  \centering
  \includegraphics[width=\textwidth]{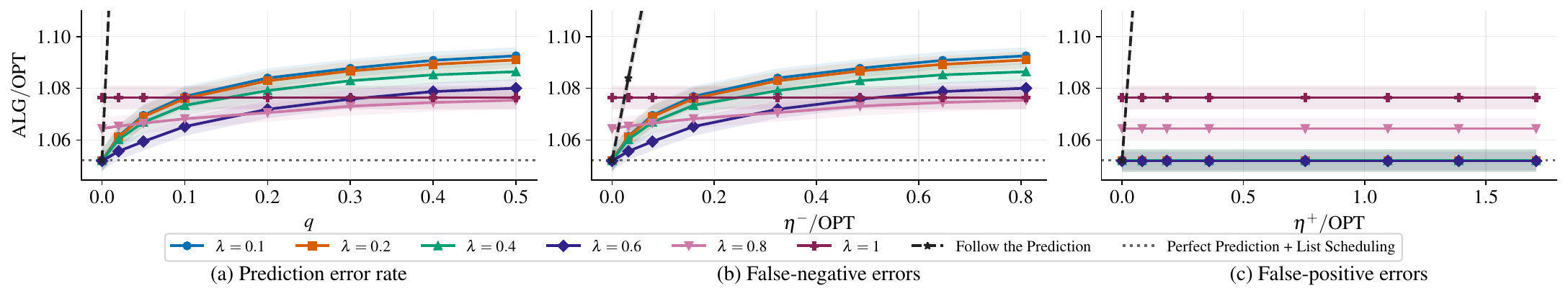}

  \vspace{-3.2mm}
  \caption{
    Numerical results.
  From left to right, the panels plot the objective ratio against the prediction error rate when both label types are corrupted, the normalized false-negative error $\eta^-/\mathrm{OPT}$, and the normalized false-positive error $\eta^+/\mathrm{OPT}$.
  }
  \label{fig:main-experiments}

  \vspace{-3.6mm}
\end{figure*}

\begin{restatable}[Consistency under perfect predictions]{corollary}{corConsistency}
\label[corollary]{cor:consistency}
  Assume $m\geq2$ and $\lambda\in(0,1]$, and set $a=a(\lambda)$ as in~\eqref{eq:a(lambda)}. Under perfect predictions, the algorithm satisfies
  \begin{equation}
    \mathrm{ALG}
    \leq
    \kappa(\lambda)\,\mathrm{OPT},
    \quad
    \kappa(\lambda)
    \triangleq
    1+
    \left(1-\frac{1}{m}\right)
    \frac{\lambda}{a(\lambda)}.
    \label{eq:perfect-prediction-consistency}
  \end{equation}
\end{restatable}

The proof is deferred to \cref{appendix:cor-consistency}, where perfect
predictions rule out Case~2 and the balancing equation for $a(\lambda)$
yields a common bound for Cases~1 and~3.

The next corollary shows that this finite-$\lambda$ guarantee approaches the lower bound of $2-1/m$ in~\cref{cor:list-scheduling-consistency-lower-bound} as the algorithm places increasing trust in the predictions.

\begin{restatable}[Asymptotic consistency]{corollary}{corAsymptoticConsistency}
\label[corollary]{cor:asymptotic-consistency}
  Under perfect predictions, for every $\varepsilon>0$, choosing
  $\lambda>0$ sufficiently small guarantees

  \vspace{-5mm}
  \begin{equation}
    \mathrm{ALG}
    \leq
    \left(
      2-1/m+\varepsilon
    \right)\mathrm{OPT}.
    \label{eq:asymptotic-consistency}
  \end{equation}
\end{restatable}

Proof is deferred to \cref{appendix:cor-asymptotic-consistency},
where rationalizing $a(\lambda)$ shows $\lambda/a(\lambda)\!\to\!1$ and hence
$\kappa(\lambda)\!\to\!2\!-\!1/m$ as $\lambda\!\to\!0$.

Thus, as $\lambda\to0$, the perfect-prediction guarantee converges to the tight ratio $2-1/m$ of list scheduling, matching the lower bound in \cref{cor:list-scheduling-consistency-lower-bound}. At the same time, the coefficient of $\eta^+$ remains $1-1/m$, while~\eqref{eq:threshold-asymptotics} shows that the coefficient of $\eta^-$ converges to $2-1/m$. Hence the error coefficients remain bounded as the algorithm places increasing trust in the predictions, yielding a smooth degradation as the prediction errors increase.

Taken together, \cref{thm:robustness,thm:smoothness} show that
the algorithm benefits from accurate predictions without sacrificing
worst-case protection:

\vspace{-4mm}
\begin{align}
  &\!\!\mathrm{ALG}
  \leq
  \min\Bigl\{
    c(\lambda)\,\mathrm{OPT},
    \label{eq:combined-performance-guarantee}
    \\[-0.6mm]
    &\rho(\lambda)\,\mathrm{OPT}
    +\left(1-\frac{1}{m}\right)\eta^+
    +
    \left(
      1+
      \left(1-\frac{1}{m}\right)
      \frac{\lambda}{a(\lambda)}
    \right)\eta^-
  \Bigr\}.\notag
\end{align}
When the prediction errors are small, the error-dependent bound captures
their effect linearly and can improve substantially over the worst-case
guarantee. As the errors increase, this bound degrades smoothly, while
the prediction-independent term $c(\lambda)\mathrm{OPT}$ remains
unchanged and caps the worst-case cost.

The trust parameter $\lambda$ controls the tradeoff between these two regimes. Taking $\lambda$ close to zero makes the sharper perfect-prediction coefficient $\kappa(\lambda)$ approach the consistency $2-1/m$, which is optimal within the list-scheduling framework, whereas $\lambda=1$ ignores the predictions and recovers the classical prediction-free guarantee. Intermediate values of $\lambda$ interpolate between these extremes. In practice, $\lambda$ can be selected on held-out data; all guarantees hold for any fixed $\lambda$.

\section{Numerical Experiments}
\label{sec:experiments}

In this section, we empirically investigate how the proposed algorithm actually behaves as the prediction quality varies.

\subsection{Experimental Setup}
\vspace{-0.4mm}

Following prior empirical studies of learning-augmented algorithms \citep{NEURIPS2018_73a427ba,BDKLP22,antoniadis2025approximation}, we generate synthetic predictions with controlled error rates to evaluate how the algorithm behaves as the prediction error varies.
We use $m=5$ machines and $n=100$ jobs. 
Processing times follow a truncated heavy-tailed Pareto distribution, while rejection penalties are drawn independently from an exponential distribution whose mean equals the average processing load of one job, $\mathbb E[p_j]/m$.
Jobs arrive in a uniformly random order.
For each instance, we compute an exact offline optimum and use its accept--reject decisions as the uncorrupted prediction.

\vspace{-0.1mm}
We evaluate $\lambda\in\{0.1,0.2,0.4,0.6,0.8,1\}$, always setting the base threshold to the robustness-optimal value $a(\lambda)$ from \cref{thm:robustness}.
Predictions are corrupted in three ways.
Let $q\in\{0,0.02,0.05,0.1,0.2,0.3,0.4,0.5\}$ denote the label-corruption probability.
In the first experiment, each optimal label is independently flipped with probability $q$.
To isolate false negatives and false positives, we additionally conduct separate experiments that independently flip optimal acceptance and rejection labels, respectively, with probability $q$.
As a baseline, \emph{Follow the Prediction} accepts or rejects each job exactly as predicted and list-schedules the accepted jobs.

\vspace{-0.1mm}
We generate 100 base instances using different random seeds, independently sampling processing times, rejection penalties, and arrival order for each one.
For each instance, we generate corrupted predictions using 20 different random seeds.
We first average results over these 20 random seeds within each base instance, then over the 100~base instances.
Curves report this latter mean, with shaded bands showing standard error.
Further generation, optimization, and aggregation details are deferred to \cref{appendix:experimental-details}. Experiments under alternative processing-time and penalty models, penalty scales, and machine counts are deferred to \cref{appendix:additional-experiments}.
 To ensure reproducibility, we publicly
release our code.\footnote{\url{https://github.com/kAIto47802/scheduling-with-rejection-and-predictions}}

\vspace{-1.5mm}
\subsection{Results and Discussion}
\vspace{-0.4mm}

The results are shown in \cref{fig:main-experiments}.

\vspace{-0.1mm}
\paragraph{Prediction error rate.}
The left panel shows the expected consistency--robustness tradeoff.
With perfect predictions, variants with $\lambda\leq0.6$ attain an average objective ratio~of approximately $1.052$, compared with $1.076$ for $\lambda=1$.
Their performance nearly matches the \emph{Perfect Prediction + List Scheduling} reference,
demonstrating the consistency guaranteed by \cref{cor:consistency}.
The remaining gap from ratio one reflects the residual difficulty of online scheduling, formalized by \cref{thm:hardness}.

\vspace{-0.1mm}
As the prediction error rate increases to $0.5$, all proposed variants remain between approximately $1.075$ and $1.093$.
In contrast, \emph{Follow the Prediction} deteriorates rapidly as the prediction error increases and soon leaves the displayed range.
This contrast illustrates the robustness guarantee established in \cref{thm:robustness}.
Moreover, the proposed curves vary gradually rather than abruptly, supporting the smooth degradation predicted by \cref{thm:smoothness}.

\vspace{-0.1mm}
Accurate predictions favor smaller values of $\lambda$ (\ie, greater trust in the predictions), whereas erroneous predictions favor larger values (\ie, less trust), illustrating how $\lambda$ controls the algorithm's reliance on predictions.
An intermediate choice such as $\lambda=0.6$ balances these regimes, attaining near-best performance for both accurate and inaccurate predictions.
When $\lambda=1$, the algorithm ignores the predictions, so its performance remains constant across error rates.

\vspace{-0.1mm}
\paragraph{False-negative and false-positive errors.}
The middle and right panels isolate the two error types, revealing a clear asymmetry.
False negatives increase the objective ratio, especially for smaller values of $\lambda$, whereas false positives leave all proposed curves essentially unchanged.

This indicates that the algorithm filters out harmful acceptance errors before they affect the objective, keeping $\eta^+_{\mathrm{ALG}}$ unchanged even as the predictor-level $\eta^+$ grows.
The desk-rejection rule provides a mechanism for this correction: it rejects every job satisfying $p_j\geq w_jm$, a condition that becomes easier to satisfy as $p_j$ increases.
Thus, false positives with large processing times are particularly unlikely to remain accepted.
Indeed, in this setting, we observed no accepted false positive with $p_j>C^\star$.
Consequently, the decision-dependent error $\eta^+_{\mathrm{ALG}}\!\triangleq\max_{j\in A\cap F^+}(p_j-C^\star)_+$ was zero throughout the experiment.
This explains why the decision-dependent inequality in \cref{eq:prediction-smoothness-bound} can be substantially sharper than the predictor-level bound. This experiment thus shows the filtering of false positives under this distribution, but does not exercise the regime $\eta^+_{\mathrm{ALG}}>0$.

\vspace{-0.9mm}
\section{Conclusion}
\vspace{-0.1mm}

We proposed a simple learning-augmented algorithm for online scheduling with rejections utilizing binary accept--reject predictions. By dynamically scaling a rejection threshold via a continuous trust parameter, our approach overcomes the classical asymptotic $1+\phi$ barrier that has stood for three decades, approaching a consistency of $2-1/m$ under perfect predictions and high trust, which is optimal among algorithms that list-schedule the accepted jobs, while preserving worst-case robustness. Both our theoretical and empirical analysis confirm that the algorithm seamlessly balances performance and safety, smoothly degrading as prediction errors increase.

\bibliography{refs}

\phantom{a}
\newpage
\appendix

\crefalias{section}{appendix}
\crefalias{subsection}{appendix}
\crefalias{subsubsection}{appendix}

\section{Omitted Proofs}
\label{appendix:omitted-proofs}

\subsection{Proof of \cref{thm:hardness}}
\label{appendix:hardness}
\thmHardness*
\begin{proof}
  Let $I$ be an instance of online makespan minimization on which the competitive ratio of $\mathcal{S}$ is arbitrarily close to $c$. We construct an instance $I'$ of scheduling with rejections using the same job sequence and processing times. Every job receives the prediction \texttt{A}, and we set $w_j=+\infty$ for every job $j$ (equivalently, the penalties may be chosen as arbitrarily large finite values). Hence, every solution with finite cost, including the optimal solution, accepts all jobs, and the predictions are perfect.

  If the learning-augmented algorithm rejects a job, its competitive ratio is unbounded. Otherwise, it accepts all jobs and passes the original sequence to $\mathcal{S}$. Since the predictions provide no information about future processing times or machine assignments, the execution seen by $\mathcal{S}$ on $I'$ is indistinguishable from its execution on $I$. The resulting schedule is therefore exactly the one produced by $\mathcal{S}$ on $I$, whose ratio can be made arbitrarily close to $c$. Hence, the learning-augmented algorithm has consistency at least $c$.
\end{proof}

\subsection{Proof of \cref{lem:structural-bound}}
\label{appendix:structural_bound}

\lemStructuralBound*
\begin{proof}
  If $A$ is nonempty, let $\ell$ be the job that completes last in the schedule. At the time $\ell$ is assigned, its machine has load at most $L(A\setminus\{\ell\})$. Therefore,
  \begin{equation}
    \begin{aligned}
      C_{\mathrm{ALG}}
      &\leq L(A\setminus\{\ell\})+p_\ell
      =L(A)+\left(1-\frac{1}{m}\right)p_\ell
      \\
      &\leq L(A)+\left(1-\frac{1}{m}\right)P.
      \label{eq:list-scheduling-accepted-jobs}
    \end{aligned}
  \end{equation}
  The same bound is immediate when $A$ is empty. Adding the rejection penalties and separating the contribution of $E$ gives
  \begin{equation}
    \begin{aligned}
      \mathrm{ALG}
      &\leq L(A)+W(R)+\left(1-\frac{1}{m}\right)P \\
      &=
      \bigl(L(A)+W(R\setminus E)+L(E)\bigr)\\
      &\hspace{15mm}
      +\left(1-\frac{1}{m}\right)P+W(E)-L(E).
      \label{eq:structural-decomposition}
    \end{aligned}
  \end{equation}

  It remains to bound the first parenthesized term. Since the algorithm rejects every job in $\mathcal{D}$, any accepted job $j$ satisfies $p_j/m<w_j$, and hence
  \begin{equation}
    L(A\cap R^\star)\leq W(A\cap R^\star).
    \label{eq:accepted-job-load-penalty}
  \end{equation}
  Conversely, the definition of $\mathcal{D}$ gives
  \begin{equation}
    W(\mathcal{D}\cap A^\star)\leq L(\mathcal{D}\cap A^\star).
    \label{eq:desk-rejected-job-penalty}
  \end{equation}
  Moreover, because $\mathcal{D}\subseteq R$ and $E=(R\setminus\mathcal{D})\cap A^\star$, we have the disjoint decomposition
  \begin{equation}
    R\setminus E=(R\cap R^\star)\mathbin{\dot\cup}
    (\mathcal{D}\cap A^\star).
    \label{eq:residual-rejection-decomposition}
  \end{equation}
  Using these observations~\eqref{eq:accepted-job-load-penalty}--\eqref{eq:residual-rejection-decomposition} and the fact that $A,R$ and $A^\star,R^\star$ each partition the job set, we obtain
  \begin{equation}
  \begin{aligned}
    &L(A)+W(R\setminus E)+L(E)
    \\
    &=
    L(A\cap A^\star)+L(A\cap R^\star)
    \\
    &\hspace{12mm}
    +W(R\cap R^\star)
    +W(\mathcal{D}\cap A^\star)+L(E)\\
    &\leq
    L(A\cap A^\star)+W(A\cap R^\star)
    \\
    &\hspace{12mm}
    +W(R\cap R^\star) + L(\mathcal{D}\cap A^\star)+L(E)\\
    &=L(A^\star)+W(R^\star)\\
    &\leq C^\star+W(R^\star)
    =\mathrm{OPT}.
    \label{eq:baseline-opt-bound}
  \end{aligned}
  \end{equation}
  Substituting this bound into~\eqref{eq:structural-decomposition} proves~\eqref{eq:structural-bound}.
\end{proof}

\subsection{Proof of \cref{thm:robustness}}
\label{appendix:robustness}

In order to prove~\cref{thm:robustness}, we first need to show the following complementary lemma.

\begin{lemma}[Residual rejection bound]\label[lemma]{lem:residual-rejection-bound}
  For every $\lambda\in(0,1]$ and $a>0$,
  \begin{equation}
    W(E)\leq\frac{a}{\lambda}C^\star.
    \label{eq:residual-penalty-bound}
  \end{equation}
  Consequently,
  \begin{equation}
    W(E)-L(E)
    \leq
    \begin{cases}
      0, & \!\!\textnormal{if}\ 0<a\leq\dfrac{\lambda}{m},\\
      \left(\dfrac{a}{\lambda}-\dfrac{1}{m}\right)C^\star,
      & \!\!\textnormal{if}\ a > \dfrac{\lambda}{m}.
    \end{cases}
    \label{eq:residual-discrepancy-bound}
  \end{equation}
\end{lemma}

\begin{proof}
  The claims are immediate if $E=\varnothing$. Otherwise, let $k$ be the last job in $E$ to arrive, and let $B_k$ denote the value of the counter immediately before $k$ arrives. Every job in $E\setminus\{k\}$ has already been rejected outside $\mathcal D$, so the counter invariant~\eqref{eq:counter-invariant} gives
  \begin{equation}
    W(E)\leq B_k+w_k.
    \label{eq:residual-last-job-counter}
  \end{equation}
  Since $k$ is rejected, its rejection test gives
  \begin{equation}
    B_k+w_k
    \leq
    \begin{cases}
      \lambda a p_k, & \text{if the prediction for $k$ is \texttt{A}},\\
      \dfrac{a}{\lambda}p_k,
      & \text{if the prediction for $k$ is \texttt{R}}.
    \end{cases}
    \label{eq:residual-last-job-threshold}
  \end{equation}
  Since $\lambda\leq1$, both cases in~\eqref{eq:residual-last-job-threshold} imply $B_k+w_k\leq(a/\lambda)p_k$. Moreover, $k\in A^\star$ implies $p_k\leq C^\star$. Together with~\eqref{eq:residual-last-job-counter}, this proves~\eqref{eq:residual-penalty-bound}.

  Similarly, the rejection test for any $j\in E$ implies $w_j\leq(a/\lambda)p_j$. Summing over $E$ yields
  \begin{equation}
    W(E)
    \leq\frac{a}{\lambda}\sum_{j\in E}p_j
    =\frac{am}{\lambda}L(E),
    \label{eq:residual-load-bound}
  \end{equation}

  If $a\leq\lambda/m$, any $j\in E$ would satisfy $w_j>p_j/m$ because $j\notin\mathcal D$, whereas its rejection condition would give $w_j\leq(a/\lambda)p_j\leq p_j/m$, a contradiction. Thus $E=\varnothing$ in this parameter range.

  If $a>\lambda/m$, then~\eqref{eq:residual-load-bound} gives
  \begin{equation}
    \begin{aligned}
      W(E)-L(E)
      \leq
      \left(1-\frac{\lambda}{am}\right)W(E)
      \leq
      \left(\frac{a}{\lambda}-\frac{1}{m}\right)C^\star,
    \end{aligned}
    \label{eq:residual-discrepancy-derivation}
  \end{equation}
  where the last inequality uses~\eqref{eq:residual-penalty-bound}. This proves~\eqref{eq:residual-discrepancy-bound}.
\end{proof}

Using \cref{lem:residual-rejection-bound}, we can now prove our algorithm's robustness and choose the $a(\lambda)$ that minimizes it, based on our trust in the predictions.

\thmRobustness*
\begin{proof}
  Define
  \begin{equation}
    F_\lambda(a)
    \triangleq
    1+\frac{m-1}{m\lambda^2}
    +\frac{a}{\lambda}-\frac{1}{m},
    \quad
    G_\lambda(a)
    \triangleq
    1+\frac{m-1}{m\lambda a}.
    \label{eq:robustness-functions}
  \end{equation}
  We first derive the competitive-ratio bound for arbitrary~$a>0$.

  \paragraph{Case 1: $P\leq C^\star$.}
  Substituting~\eqref{eq:residual-discrepancy-bound} into the structural bound~\eqref{eq:structural-bound}, and using $C^\star\leq\mathrm{OPT}$, gives
  \begin{equation}
    \mathrm{ALG}
    \leq
    \begin{cases}
      \displaystyle
      \left(2-\frac{1}{m}\right)\mathrm{OPT},
      & \displaystyle \text{if }0<a\leq\frac{\lambda}{m},\\[2mm]
      \displaystyle
      \left(2-\frac{2}{m}+\frac{a}{\lambda}\right)\mathrm{OPT},
      & \displaystyle \text{if }a>\frac{\lambda}{m}.
    \end{cases}
    \label{eq:robustness-small-P}
  \end{equation}

  \paragraph{Case 2: $P>C^\star$.}
  Let $j$ be an accepted job with $p_j=P$, and let $B_j$ be the counter immediately before its arrival. Since $p_j>C^\star$, the optimal solution cannot accept $j$, and hence $j\in R^\star$. If the prediction for $j$ is \texttt{A}, the acceptance condition gives $\lambda aP<B_j+w_j$. If it is \texttt{R}, the acceptance condition and $\lambda\leq1$ give
  $
    \lambda aP
    \leq(a/\lambda)P
    <B_j+w_j
  $.
  Thus $\lambda aP<B_j+w_j$ in either case.
  The previously rejected jobs outside $\mathcal D$ that belong to $A^\star$ contribute at most $W(E)$. Those belonging to $R^\star$, together with the current job $j\in R^\star$, contribute at most $W(R^\star)$. Therefore, by the counter invariant~\eqref{eq:counter-invariant},
  \begin{equation}
    B_j+w_j
    =W(R_{<j}\setminus\mathcal D)+w_j
    \leq W(E)+W(R^\star),
    \label{eq:large-job-counter-bound}
  \end{equation}
  and consequently
  \begin{equation}
    P
    <\frac{1}{\lambda a}
    \bigl(W(E)+W(R^\star)\bigr).
    \label{eq:large-job-bound}
  \end{equation}

  If $0<a\leq\lambda/m$, \cref{lem:residual-rejection-bound} gives $E=\varnothing$. Combining~\eqref{eq:large-job-bound} with~\eqref{eq:structural-bound} then yields
  \begin{equation}
    \mathrm{ALG}
    \leq
    \mathrm{OPT}
    +\frac{m-1}{m\lambda a}W(R^\star)
    \leq G_\lambda(a)\,\mathrm{OPT}.
    \label{eq:robustness-large-P-small-a}
  \end{equation}
  If $a>\lambda/m$, using~\eqref{eq:residual-penalty-bound}, \eqref{eq:residual-discrepancy-bound}, and~\eqref{eq:large-job-bound} in~\eqref{eq:structural-bound} gives
  \begin{align}
    \mathrm{ALG}
    &<
    \mathrm{OPT}
    +\frac{m-1}{m\lambda a}
    \bigl(W(E)+W(R^\star)\bigr)
    +\left(\frac{a}{\lambda}-\frac{1}{m}\right)C^\star
    \notag\\
    &\leq
    \mathrm{OPT}
    +\left(
      \frac{m-1}{m\lambda^2}
      +\frac{a}{\lambda}-\frac{1}{m}
    \right)C^\star
    +\frac{m-1}{m\lambda a}W(R^\star)
    \notag\\
    &=
    F_\lambda(a)C^\star
    +G_\lambda(a)W(R^\star)
    \label{eq:robustness-large-P-large-a}\\
    &\leq
    \max\{F_\lambda(a),G_\lambda(a)\}\,\mathrm{OPT}.\notag
  \end{align}

  It remains to combine the two cases. For $0<a\leq\lambda/m$, the Case~2 bound $G_\lambda(a)$ in~\eqref{eq:robustness-large-P-small-a} dominates the corresponding Case~1 bound in~\eqref{eq:robustness-small-P}, since
  \begin{equation}
    G_\lambda(a)-\left(2-\frac{1}{m}\right)
    =
    \frac{m-1}{m}
    \left(\frac{1}{\lambda a}-1\right)
    \geq0.
    \label{eq:small-a-dominance}
  \end{equation}
  For $a>\lambda/m$, the term $F_\lambda(a)$ in the Case~2 bound~\eqref{eq:robustness-large-P-large-a} likewise dominates the corresponding Case~1 bound in~\eqref{eq:robustness-small-P}, since
  \begin{equation}
    F_\lambda(a)
    -\left(2-\frac{2}{m}+\frac{a}{\lambda}\right)
    =
    \frac{m-1}{m}
    \left(\frac{1}{\lambda^2}-1\right)
    \geq0.
    \label{eq:large-a-dominance}
  \end{equation}
  Hence, for arbitrary predictions and arbitrary $a>0$,
  \begin{equation}
    \frac{\mathrm{ALG}}{\mathrm{OPT}}
    \leq
    \begin{cases}
      G_\lambda(a),
      & \displaystyle \text{if }0<a\leq\frac{\lambda}{m},\\[1mm]
      \max\{F_\lambda(a),G_\lambda(a)\},
      & \displaystyle \text{if }a>\frac{\lambda}{m}.
    \end{cases}
    \label{eq:robustness-arbitrary-a}
  \end{equation}

  We finally minimize this bound over $a$. The function $G_\lambda$ is strictly decreasing, whereas $F_\lambda$ is strictly increasing. At the boundary,
  \begin{equation}
    F_\lambda\left(\frac{\lambda}{m}\right)
    =
    1+\frac{m-1}{m\lambda^2}
    <
    1+\frac{m-1}{\lambda^2}
    =
    G_\lambda\left(\frac{\lambda}{m}\right),
    \label{eq:robustness-boundary-comparison}
  \end{equation}
  where the strict inequality uses $m\geq2$. Moreover,
  \begin{equation}
    \lim_{a\to\infty}F_\lambda(a)=+\infty,
    \qquad
    \lim_{a\to\infty}G_\lambda(a)=1.
    \label{eq:robustness-function-limits}
  \end{equation}
  It follows that $F_\lambda$ and $G_\lambda$ have a unique intersection in $(\lambda/m,\infty)$. The bound~\eqref{eq:robustness-arbitrary-a} decreases up to this intersection and increases thereafter, so the intersection is its unique global minimizer.

  Equating the two functions gives
  \begin{equation}
    \begin{aligned}
      &F_\lambda(a)=G_\lambda(a)
      \\
      &\Leftrightarrow
      (\lambda m)a^2
      +(m-1-\lambda^2)a
      -\lambda(m-1)=0.
    \end{aligned}
    \label{eq:robustness-balancing-equation}
  \end{equation}
  The unique positive root is precisely $a(\lambda)$ in~\eqref{eq:a(lambda)}. Substitution into $G_\lambda$ gives
  $G_\lambda(a(\lambda))=c(\lambda)$,
  with $c(\lambda)$ as in~\eqref{eq:robust_competitive_ratio}. This proves the theorem.
\end{proof}

\subsection{Proof of \cref{lem:prediction-sensitive-residual-bound}}
\label{appendix:prediction-sensitive-residual-bound}
\lemPredictionSensitiveResidualBound*
\begin{proof}
  The claims are immediate if $E_A=\varnothing$. Otherwise, let $k$ be the last job in $E_A$ to arrive, and let $B_k$ be the counter immediately before its arrival. Every job in $E_A\setminus\{k\}$ was rejected before $k$ outside $\mathcal D$. The counter invariant~\eqref{eq:counter-invariant} and the rejection condition for the \texttt{A} prediction therefore give
  \begin{equation}
    W(E_A)
    \leq B_k+w_k
    \leq\lambda a p_k
    \leq\lambda a C^\star,
    \label{eq:predicted-accepted-last-job}
  \end{equation}
  proving~\eqref{eq:predicted-accepted-residual-penalty}.

  If $\lambda a\leq1/m$, any $j\in E_A$ would satisfy $w_j>p_j/m$ because $j\notin\mathcal D$, whereas its rejection condition would give $w_j\leq\lambda a p_j\leq p_j/m$, a contradiction. Hence $E_A=\varnothing$ in this parameter range.

  Suppose now that $\lambda a>1/m$. Summing $w_j\leq\lambda a p_j$ over $E_A$ gives
  \begin{equation}
    W(E_A)\leq\lambda amL(E_A).
    \label{eq:predicted-accepted-residual-load}
  \end{equation}
  Combining~\eqref{eq:predicted-accepted-residual-penalty} and~\eqref{eq:predicted-accepted-residual-load}, we obtain
  \begin{equation}
    \begin{aligned}
      W(E_A)-L(E_A)
      &\leq
      \left(1-\frac{1}{\lambda am}\right)W(E_A)\\
      &\leq
      \left(\lambda a-\frac{1}{m}\right)C^\star.
    \end{aligned}
    \label{eq:predicted-accepted-residual-derivation}
  \end{equation}
  Together with the case $E_A=\varnothing$, this proves~\eqref{eq:predicted-accepted-residual-discrepancy}.
\end{proof}

\subsection{Proof of \cref{cor:consistency}}
\label{appendix:cor-consistency}
\corConsistency*
\begin{proof}
  Under perfect predictions, $\widehat A=A^\star$ and $\widehat R=R^\star$. Hence $E_R=\varnothing$ and $\eta^-_{\mathrm{ALG}}=0$. Moreover, Case~2 cannot occur: if $P_A=P>C^\star$, then a job attaining $P_A$ belongs to $\widehat A=A^\star$, contradicting the fact that every job in $A^\star$ has processing time at most $C^\star$.

  In Case~1,~\eqref{eq:smoothness-case-small-P} gives
  \begin{equation}
    \mathrm{ALG}
    \leq
    (1+r+\alpha_\lambda)\,\mathrm{OPT}.
    \label{eq:perfect-prediction-case-1}
  \end{equation}
  In Case~3, using $E_R=\varnothing$ and $\eta^-_{\mathrm{ALG}}=0$ in~\eqref{eq:predicted-R-substitution} gives
  \begin{equation}
    \mathrm{ALG}
    <
    \mathrm{OPT}
    +(r\lambda^2+\alpha_\lambda)C^\star
    +r\frac{\lambda}{a}W(R^\star).
    \label{eq:perfect-prediction-case-3}
  \end{equation}
  Since $\mathrm{OPT}=C^\star+W(R^\star)$, it follows that
  \begin{equation}
    \mathrm{ALG}
    \leq
    \left(
      1+
      \max\left\{
        r\lambda^2+\alpha_\lambda,\,
        r\frac{\lambda}{a}
      \right\}
    \right)\mathrm{OPT}.
    \label{eq:perfect-prediction-case-3-ratio}
  \end{equation}

  The balancing equation~\eqref{eq:robustness-balancing-equation} implies
  \begin{equation}
    r\frac{\lambda}{a}
    =
    r+\lambda a-\frac{\lambda^2}{m}.
    \label{eq:consistency-balancing-identity}
  \end{equation}
  Recall from the proof of~\cref{thm:robustness} that $a(\lambda)>\lambda/m$. If $\lambda a\leq1/m$, then $\alpha_\lambda=0$ and~\eqref{eq:consistency-balancing-identity} gives $r\lambda/a>r$. If $\lambda a>1/m$, then
  \begin{equation}
    r\frac{\lambda}{a}-(r+\alpha_\lambda)
    =
    \frac{1-\lambda^2}{m}
    \geq0.
    \label{eq:consistency-coefficient-dominance}
  \end{equation}
  Thus, in either case,
  \begin{equation}
    r\frac{\lambda}{a}
    \geq
    r+\alpha_\lambda
    \geq
    r\lambda^2+\alpha_\lambda.
    \label{eq:consistency-case-dominance}
  \end{equation}
  Therefore, $r\lambda/a$ dominates the additional coefficients in both Cases~1 and~3, proving~\eqref{eq:perfect-prediction-consistency}.
\end{proof}

\subsection{Proof of \cref{cor:asymptotic-consistency}}
\label{appendix:cor-asymptotic-consistency}
\corAsymptoticConsistency*
\begin{proof}
  By~\cref{cor:consistency}, under perfect predictions we have $\mathrm{ALG}\leq\kappa(\lambda)\mathrm{OPT}$.
  Rationalizing~\eqref{eq:a(lambda)} gives
  \begin{equation}
    \frac{a(\lambda)}{\lambda}
    =
    \frac{2(m-1)}
    {\Delta_\lambda+m-1-\lambda^2}.
    \label{eq:threshold-rationalization}
  \end{equation}
  Since $\Delta_\lambda\to m-1$ as $\lambda\to0$, it follows that
  \begin{equation}
    \frac{a(\lambda)}{\lambda}\to1,
    \qquad
    \frac{\lambda}{a(\lambda)}\to1,
    \qquad
    \lambda a(\lambda)\to0.
    \label{eq:threshold-asymptotics}
  \end{equation}
  Consequently,
  \begin{equation}
    \kappa(\lambda)\to2-\frac{1}{m}.
    \label{eq:consistency-coefficient-limit}
  \end{equation}
  This proves~\eqref{eq:asymptotic-consistency}.
\end{proof}

\begin{figure*}[t!]
  \centering
  \includegraphics[width=\textwidth]{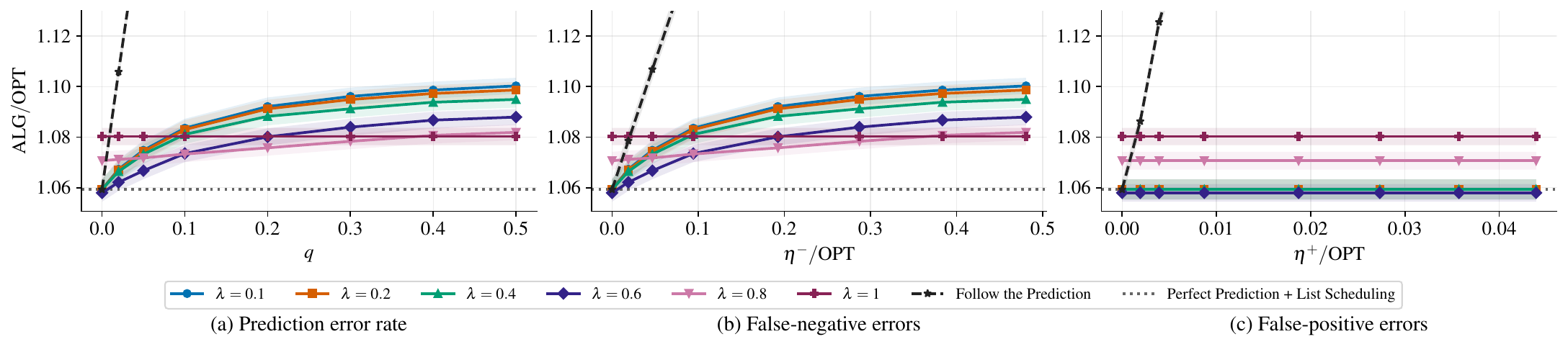}\par
  \vspace{-1mm}
  {\small\textbf{Exponential processing times}\par}
  \vspace{-0.5mm}
  \includegraphics[width=\textwidth]{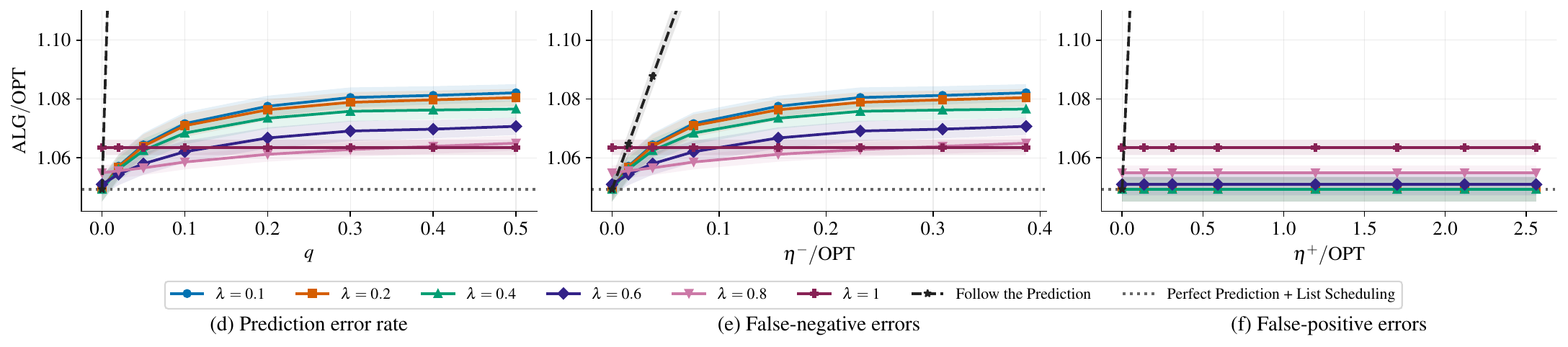}\par
  \vspace{-1mm}
  {\small\textbf{Rejection-penalty scale $0.5$}\par}
  \vspace{-0.5mm}
  \includegraphics[width=\textwidth]{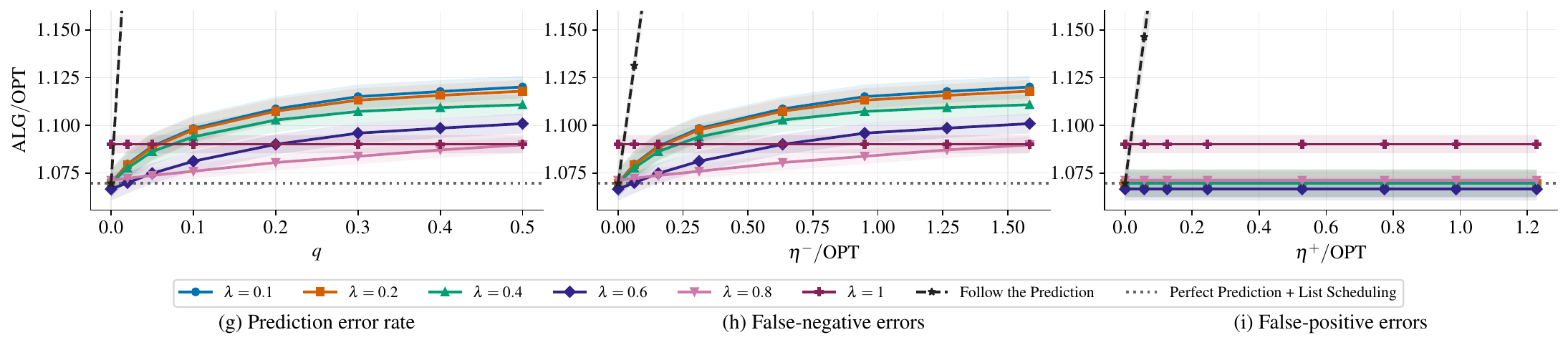}\par
  \vspace{-1mm}
  {\small\textbf{Rejection-penalty scale $2$}\par}
  \vspace{-0.5mm}
  \includegraphics[width=\textwidth]{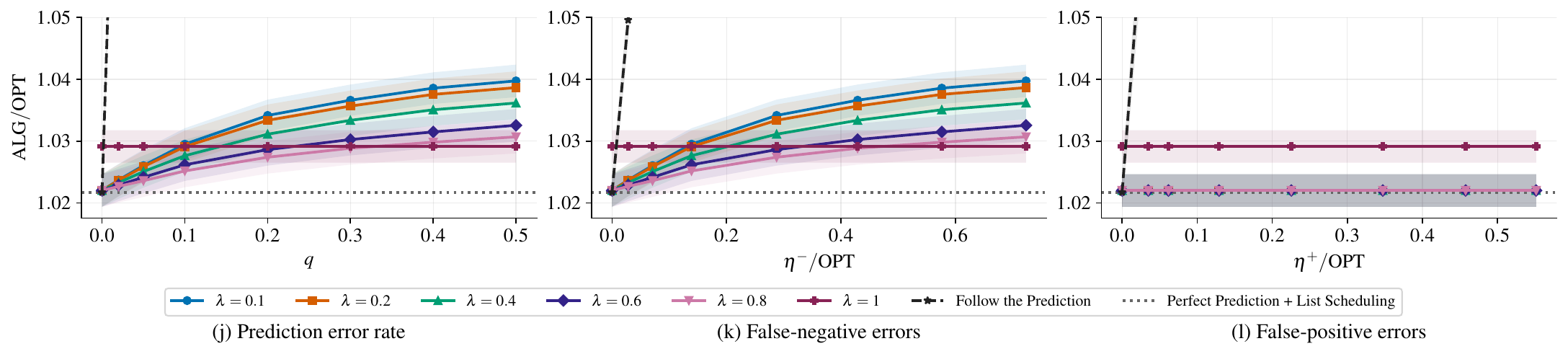}\par
  \vspace{-1mm}
  {\small\textbf{$m=2$ machines and $n=40$ jobs}\par}
  \vspace{-0.5mm}
  \includegraphics[width=\textwidth]{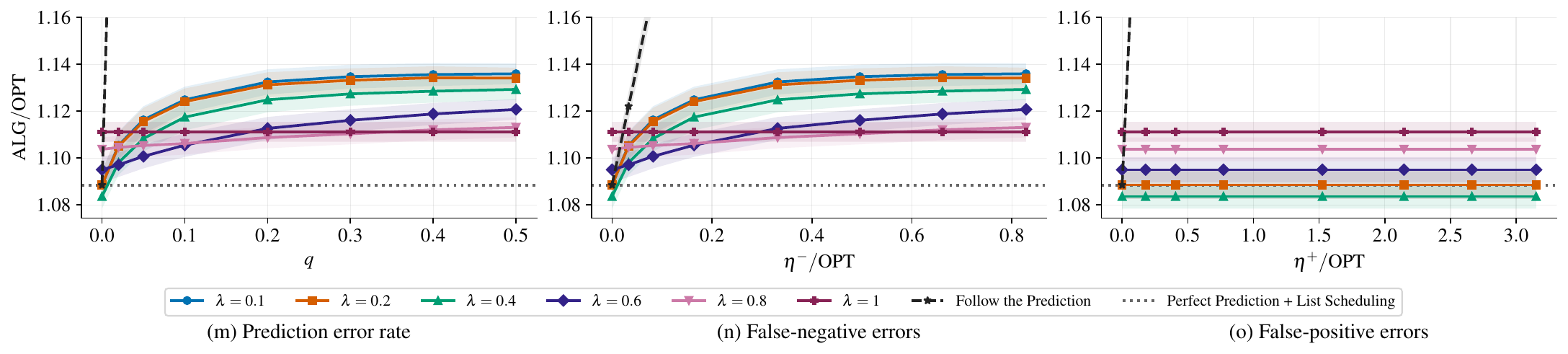}\par
  \vspace{-1mm}
  {\small\textbf{$m=10$ machines and $n=200$ jobs}\par}
  \caption{Results under alternative synthetic settings.
  The setting is shown below each row; within each row, the panels show prediction error rate, false-negative errors, and false-positive errors from left to right.
  Lines follow the conventions of \cref{fig:main-experiments}.}
  \label{fig:additional-experiments}
\end{figure*}

\section{Experimental Details}
\label{appendix:experimental-details}

\paragraph{Prediction generation.}
For each base instance, we draw independent standard Pareto samples with shape parameter $1.1$, add one to obtain support on $[1,\infty)$, and truncate them at the $0.999$ quantile.
We rescale the resulting vector to have sample mean $1000$ and round to positive integers.
Rejection penalties are independent exponential random variables with mean $1000/m=200$, also rounded to positive integers.
A separate random permutation determines the arrival order.

\paragraph{Implementation details.}
All experiments are implemented in Python 3.13.11.
We compute optimal schedules using the CP-SAT solver in OR-Tools.
We use OR-Tools version 9.15.6755 and NumPy version 2.5.1.

\paragraph{Machine specifications.}
All experiments are run on a single machine with an Intel\textsuperscript{\textregistered} Core\textsuperscript{TM} Ultra 7 155H CPU (22 logical CPUs) and 16\,GB RAM, running Arch Linux.

\section{Additional Experimental Results}
\label{appendix:additional-experiments}

\subsection{Experimental Settings}

We conduct five additional experiments, varying one component of the setup in \cref{sec:experiments} at a time.
All experiments retain the same trust values, prediction-corruption mechanisms, 100 base instances, 20 prediction realizations per instance, and aggregation procedure.
First, we replace the Pareto processing times with independent exponential samples, again rescaling each instance to have sample mean $1000$.
Second, we change the mean rejection penalty from $\mathbb E[p_j]/m$ to $0.5\mathbb E[p_j]/m$ and $2\mathbb E[p_j]/m$.
Finally, we consider $m=2$ and $m=10$ machines with $n=40$ and $n=200$ jobs, respectively, keeping the ratio $n/m=20$ fixed.

\subsection{Results and Discussion}

The results are shown in \cref{fig:additional-experiments}.
Across all five settings, the qualitative behavior from \cref{fig:main-experiments} persists.
Under perfect predictions, smaller values of $\lambda$ closely track the perfect-prediction reference, demonstrating consistency across all five settings.
This behavior accords with \cref{cor:asymptotic-consistency}: as $\lambda\to0$, the worst-case consistency approaches the optimal lower bound $2-1/m$ for the list-scheduling framework established in \cref{cor:list-scheduling-consistency-lower-bound}.
As the prediction error increases, the proposed curves degrade gradually rather than abruptly, demonstrating smoothness.
In every setting, \emph{Follow the Prediction} deteriorates rapidly and leaves the displayed range at error rates well below $q=0.5$, whereas every proposed variant remains at most $1.136$ even at $q=0.5$, demonstrating the algorithm's robustness to prediction errors.
Accurate predictions favor smaller values of $\lambda$ and hence greater reliance on the predictions, whereas inaccurate predictions favor larger values and hence less reliance.

An intermediate choice such as $\lambda=0.6$ balances these regimes, attaining near-best performance under both accurate and inaccurate predictions.
When $\lambda=1$, the algorithm ignores the predictions, so its performance remains constant across error rates.

Furthermore, the false-positive curves remain flat in all cases.
Indeed, $\eta^+_{\mathrm{ALG}}$ is zero in every additional setting, including the $m=10$ experiment where $\eta^+/\mathrm{OPT}$ reaches approximately $3.15$.
This further confirms that the decision-dependent error in \cref{eq:prediction-smoothness-bound} can be much smaller than the predictor-level error after the algorithm has corrected harmful advice.

Thus, the observed consistency, smoothness, robustness, performance dependence on $\lambda$, and substantial reduction from the predictor-level $\eta^+$ to the decision-dependent $\eta^+_{\mathrm{ALG}}$ are not specific to the heavy-tailed processing-time distribution or to a single penalty scale and problem size.

\end{document}